# Identification of stability prone electric power system conditions with a dynamic security assessment tool

Matjaž ŠKRLEC
*University of Ljubljana*
*Faculty of Electrical Engineering*
Ljubljana, Slovenia
Matjaz.Skrlec@fe.uni-lj.si

Jernej LASNIK
*ELES d.o.o.*
*Combined Transmission and Distribution System Operator*
Ljubljana, Slovenia
Jernej.Lasnik@Eles.si

Urban RUDEŽ
*University of Ljubljana*
*Faculty of Electrical Engineering*
Ljubljana, Slovenia
Urban.Rudez@fe.uni-lj.si

***Abstract*—System operators play a key role in maintaining the secure and reliable operation of modern power systems. However, increasing electricity demand, the integration of renewable energy sources, and changes in electricity market structures have gradually reduced system resilience to contingencies. As a result, the need for online monitoring of dynamic stability has increased, since conventional offline studies based on assumed worst case scenarios may fail to identify the actual most critical operating states. This paper presents a new tool for dynamic security assessment of the Slovenian power system. The tool is based on a dynamic model comprising a detailed representation of the Slovenian high-voltage network and a simplified equivalent of neighboring countries. For online application, the model is automatically initialized using data from the energy management system, while steady-state accuracy is verified against field measurements. Once validated, automated simulations are performed to assess transient, frequency, and small signal stability under severe contingencies. To support operational decision-making, the most relevant stability indicators are extracted, including critical clearing times, minimum and maximum frequency, maximum absolute rate of change of frequency, frequency margin, and relative damping of oscillatory modes. In addition to online use, the tool can also be applied for offline studies such as operational planning and statistical security assessment of historical operating states. A case study based on historical Slovenian power system recordings is presented, where the analysis identified near-critical operating conditions, revealed their underlying causes, and enabled the formulation of remedial actions. The results demonstrate the practical value and applicability of the proposed tool for enhancing power system security.**

## I. INTRODUCTION

Electric power systems (EPSs) are fundamental to modern society, underpinning nearly every aspect of daily life through grid-connected electrical devices. In recent years, however, transmission system operators (TSOs) have faced growing challenges in maintaining secure and reliable operation due to large-scale inverter-based resources such as photovoltaics, wind power, and battery storage, evidenced by multiple disturbances across the ENTSO-E network ([1], [2], [3], [4]). To mitigate such risk, TSOs in the European Union are required under EU regulations to perform near real-time (typically every 1-5 minutes) N-1 steady-state security assessment for contingencies affecting power flows. Yet, declining system inertia, driven by the retirement of coal fired plants and reduced reliance on conventional generation during periods of high renewable output raises concerns about transient instability during the transition from N to N-1 conditions, even when steady-state criteria are satisfied. As a result, many TSOs worldwide have implemented real-time or near real-time dynamic security assessment (DSA) tools. These include applications for voltage and transient stability monitoring in regions such as Bosnia and Herzegovina and Morocco [5], as well as solutions in the United States ([6], [7]) and Australia [8] that address challenges like balancing model accuracy with computational efficiency, enabling operator-driven flexibility in system constraints, and ensuring robust system validation through redundant assessments. Across these implementations, a consistent theme is the importance of usability, model maintenance, and continuous updates to ensure accurate and actionable stability analysis.

Although these solutions are based on similar core principles, their implementations differ significantly, since models, adaptation methods, computational approaches, and result visualisation must align with the specific needs of each TSO and its network. This paper presents a dedicated DSA tool developed for the stability assessment of the Slovenian EPS operated by the combined transmission and distribution system operator ELES. The tool has been validated using historical data, where it successfully identified contingencies with the potential to cause system instability. The underlying causes of these critical scenarios have been examined, and appropriate remedial actions are proposed to support more secure and reliable operation of the Slovenian EPS.

## II. DYNAMIC SECURITY ASSESSMENT

A high-level schematic of the DSA tool is shown in Fig. 1. The process begins by supplying steady-state data to the dynamic model construction stage. The inputs include a *.dgs* file, native to DIgSILENT PowerFactory containing the network topology and setpoints of elements within the Slovenian EPS and a *.raw* file, native to PSS/E, which represents the steady-state model of the observability area. These data are used to build and parametrize a unified dynamic model for further analysis. The model construction itself is nontrivial and is explained in Section III.

This work was funded by the Slovenian Research and Innovation Agency through the research program Electric Power Systems No. P2-0356 and project Artificial intelligence based real-time power system stability assessment (AI-ASSIST), L2-50053.

This work was supported by the EU Horizon project “TwinEU”, with Grand agreement ID: 101136119. This paper reflects only the authors’ views and the European Commission is not responsible for any use that may be made of the information contained therein.

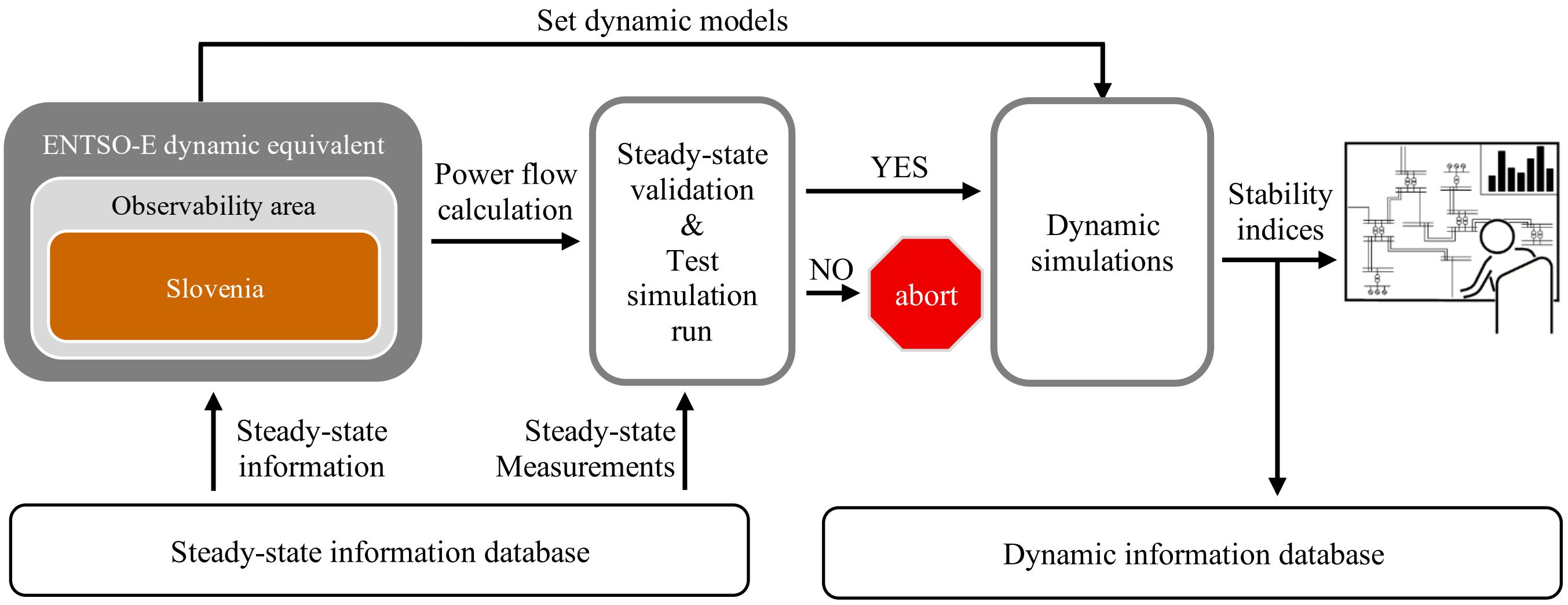

**Fig. 1**: Overview of the dynamic security assessment procedure.

After the model is established, a power flow calculation is carried out and its results are validated against steady-state field measurements to ensure proper initialization. If the computed average line flows and bus voltages in the Slovenian EPS differ from measured values by more than 5%, the DSA process is halted to avoid unreliable conclusions. In addition, a long time domain simulation run without contingencies is carried out to evaluate the models inherent dynamic response. This step is intended to identify unintended oscillations between generators that may arise from approximate controller settings. If such oscillations are detected, or if a significant steady-state offset, due to power flow solution exceeding governor limits occurs, the process is likewise stopped to ensure result reliability. Otherwise, the workflow proceeds with a series of dynamic simulations, from which relevant stability indices are derived. These indices are chosen to provide operators with the essential insights needed for rapid information evaluation of system stability. They are displayed graphically to maximize clarity while minimizing unnecessary information. Additionally, all indices are archived in a time-stamped database, allowing for historical analysis and supporting the identification of potential issues within the DSA process.

## III. The Dynamic Model of the Slovenian Power System

An integral part of any DSA tool is the dynamic model employed to assess dynamic stability of the operating point under consideration. For the Slovenian EPS, the DSA tool relies on two distinct models which, owing to their different origins, are merged each time a new system state is evaluated.

### *A. The Dynamic Model of the Slovenian EPS*

The first segment is the detailed dynamic model of the Slovenian EPS, provided by ELES, encompassing the 400 kV, 220 kV and 110 kV grid, sixth-order models of all synchronous generators connected to the transmission grid of Slovenia, equipped with their corresponding turbine governors and excitation systems, reactive power compensations devices and Flexible AC Transmission System (FACTS) devices connected to the high-voltage (HV) grid and the equivalent consumption elements in included substations. The tie-line connections with neighboring countries are substituted with equivalent generators, whose purpose is to guarantee an accurate power flow in the model.

### *B. The Observability Area Model*

The Slovenian EPS forms part of the significantly larger Central European (CE) synchronous area, which means that elements beyond its national borders continue to exert a considerable influence on its dynamic behavior. For this reason, a wider representation of the EPS surrounding Slovenia, referred to as the observability area (OA), is employed to supplement the dynamic model of the Slovenian EPS. It includes the 400 kV and 220 kV grids of Austria, Bosnia and Herzegovina, Montenegro, a substantial portion of Hungary and Italy, a smaller portion of Switzerland and the 400 kV, 220 kV and 110 kV systems of Slovenia and Croatia. The OA model is derived from ELES’s energy management system (EMS), where it is mainly applied for steady-state analyses. Consequently, generation units, loads, and compensation devices are represented by simplified models of synchronous generators, aggregated loads, and shunt impedances, all connected directly to the HV transmission network. The power flow within the OA model is still influenced by the generation sources and portions of the CE EPS that are not explicitly represented. Therefore, certain substations located at the boundary of the OA are equipped with equivalent generators that maintain the balance of power exchanges into and out of the modeled area.

### *C. Model Preperation and Merging*

Since the source OA model does not represent dynamic behavior, for DSA, its steady-state generator representations are replaced with sixth-order synchronous machine models equipped with appropriate governor and excitation controllers. As detailed dynamic model parameters are often classified for national security reason, generic machine and controller parameters were adopted instead, based on recommendations provided in [9] and [10], while taking into account the known power plant technologies and rated machine characteristics. Because fossil-fueled and nuclear generation still account for the majority of primary energy sources in European electricity production [11], the equivalent generators located at the boundaries of the model were represented as equivalent synchronous machines driven by steam turbines. The machine and controller parameters were subsequently tuned to reproduce the dynamic response of the real system following a generator outage in Slovenia, with the simulated response validated against phasor measurement unit recordings. Table I presents the types of governor and excitation controllers applied to the various categories of generating units.

After incorporating dynamic behavior into the OA model, it is integrated with the dynamic model of the Slovenian EPS by connecting the two models at the tie-lines along the Slovenian border. To eliminate overlapping representations, the Slovenian region of the OA model and the equivalent generators at the boundary of the dynamic Slovenian EPS model are removed prior to connecting the models. The extent of the resulting model is illustrated in Fig. 2.

ELES’s EMS utilizes a state estimator to derive the most accurate possible representation of the EPS operating state from the available measurement data. Measurements received from neighboring countries are frequently of limited reliability, which may cause synchronous generator setpoints to fall outside their rated operating limits. If a dynamic simulation is then initiated, the governor limiters act to restore these setpoints to their permissible ranges, thereby creating artificial dynamic responses in the EPS even when no contingency has been simulated. Accordingly, as the final stage of model preparation, the generator setpoints within the OA are checked and corrected whenever rating violations are identified. To maintain the original power-flow conditions, all active power corrections are balanced through the introduction of equivalent load models, while reactive power corrections are compensated by adding shunt impedance elements at the affected buses. The entire model preparation procedure, including dynamic model assignment, model merging, and operating point correction, was implemented as an automated Python workflow, enabling consistent and repeatable generation of dynamic simulation models from SCADA snapshots.

## IV. Dynamic Stability Indices and Their Assessment

At present, three conventional categories of stability [12] are considered when evaluating the dynamic security of the Slovenian EPS — transient stability, frequency stability and small signal stability. Presenting the results of these stabilities in a clear and intuitive manner is of key importance, as control room operators should not be burdened with unnecessary detail unless it is specifically requested. An effective solution is to condense the outcomes of dynamic simulations into a limited set of numerical indicators (stability indices) and display only those that are most critical.

### *A. Transient Stability*

Transient stability describes the capability of synchronous machines to preserve synchronism following a severe disturbance within the EPS. Synchronism depends on the balance between the electromagnetic torque in the air gap and the mechanical torque acting on the shaft of the synchronous machine. To evaluate transient stability, three-phase faults on transmission lines, followed by line tripping, are simulated, and the generator rotor angles are monitored throughout the simulation.

TABLE I. Types of applied governors and excitation controllers in the observability area model

| Unit Type | Governor | Excitation Controller |
| --- | --- | --- |
| Gas | GAST | ST1A |
| Nuclear | TGOV1 | ST7B |
| Steam | TGOV1 | ST4B |
| Hydro | IEEE_Hydro1 | AC6A |
| Border node | IEEE_Steam1 | ST4B |

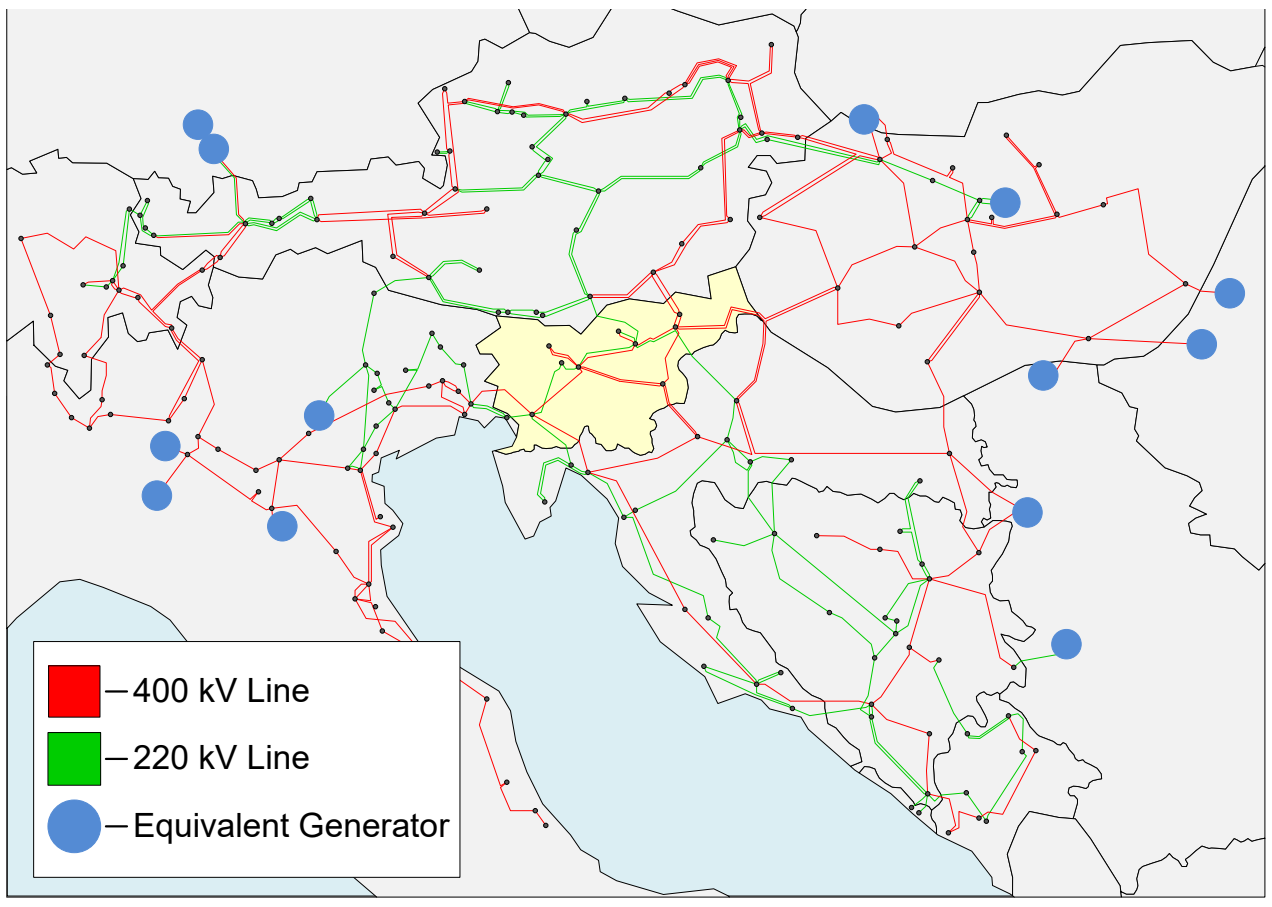

**Fig. 2**: Extent of the dynamic model.

Initially, instability was identified when the rotor angle of any generator deviated from the center of angles (COA) by more than 540°. However, further investigation showed that a more appropriate stability criterion is based on the relative separation between generator rotor angles. Specifically, the system is considered unstable if the difference between the rotor angles of any two generators, after subtracting their respective steady-state rotor angles, exceeds 180°. This criterion is more robust because, in large network models, generators may already exhibit substantial steady-state rotor angle differences under normal operating conditions. If this criterion is not violated throughout the simulation, the system is classified as transiently stable.

The critical clearing time (CCT) was chosen as the transient stability indicator. For a specific contingency and location, the CCT denotes the maximum disturbance duration for which all machines remain in synchronism. It is determined by systematically varying the fault clearing time and applying the bisection method to converge to the boundary between stable and unstable system behavior with the desired degree of accuracy. Critical clearing times below 150 ms are considered as values that warrant special attention, as this corresponds to the upper limit of the required operating time for the first zone of distance protection, which means that the faults may not be arrested quickly enough, causing the subsequent tripping of critical generators.

### *B. Frequency Stability*

Frequency stability refers to the ability of the EPS to maintain an acceptable steady-state frequency following a major disturbance that causes an imbalance between the generation and consumption of active power. The DSA tool evaluates it through simulation of outages of larger generating units in Slovenia and monitoring the rotor speed of the remaining synchronous machines. Three indicators are used for frequency stability assessment: (*i*) the minimum/maximum frequency reached during the simulation, (*ii*) the maximum recorded absolute rate of change of frequency ($|RoCoF|$), and (*iii*) the corresponding stability margin ($M(t)$), which is defined as:

$$M(t) = \frac{f_{\text{THR}} - f(t)}{\left|RoCoF(t)\right|} \tag{1}$$

where $f_{\text{THR}}$ represents the limiting frequency value that is still considered acceptable and $f(t)$ the measured frequency at time $t$.

All indicators are determined by observing the angular speed of machines ($\omega_{\text{MECH}}$), which is converted to the EPS frequency reference frame using the respective machines number of rotor pole pairs ($n_{\text{pp}}$).

$$f_{\text{GEN}} = \frac{n_{\text{pp}} \cdot \omega_{\text{MECH}}}{2\pi} \tag{2}$$

Frequencies below 49 Hz and above 51 Hz are considered to exceed acceptable stability limits. These thresholds are based on national regulations, which require generating units to remain in continuous operation within the 49-51 Hz frequency range. Similarly, national regulations require generating units to remain in operation for $|RoCoF|$ values below 2 Hz/s, measured using a 500 ms averaging sliding window. Consequently, this threshold is used as the criterion for assessing the systems RoCoF stability. At present, no national regulations specify an acceptable stability margin. Therefore, the stability margin is reported for informational purposes only and serves as guidance for system operators.

### *C. Small Signal Stability*

Small signal stability concerns the ability of the EPS to remain in synchronism when exposed to minor disturbances, such as small changes in load or generation. The resulting deviations of the rotor angles of synchronous machines from the equilibrium point are small enough, that they allow the nonlinear EPS system equations to be accurately approximated by a linearized model around the operating point. Once linearized, the eigenvalues of the system state matrix, together with the associated modal analysis, identify the oscillatory modes that govern system behavior and determine small signal stability characteristics.

For the small signal stability assessment of the Slovenian EPS, the oscillatory modes and their corresponding participation factors are obtained through QR decomposition of the state matrix. Owing to the relatively limited size of the Slovenian EPS, only local oscillatory modes with frequencies between 0.8 and 3 Hz are currently considered.

The principal small signal stability indicator is the location of oscillatory modes in the complex plane, defined by their absolute damping $\sigma$ and frequency $\omega$. The mode frequency indicates the nature and extent of the oscillations (local area or inter area), while the absolute damping describes the rate at which the oscillation amplitude decays. Relative damping $\xi$ is used to indicate the severity of individual modes:

$$\xi = \frac{\sigma}{\sqrt{\sigma^2 - \omega^2}} \tag{3}$$

In literature, it is generally accepted that oscillation modes with relative damping values between 3% and 5% warrant special attention, whereas modes with values below 3% are considered critical and require remedial actions to increase their damping. A similar classification has been adopted in the design of the presented DSA tool. Operating scenarios in which all oscillation modes exhibit relative damping values above 5% are classified as stable, scenarios containing one or more modes with damping ration between 3% and 5% are classified as marginally stable, and scenarios containing one or more modes with damping ratios below 3% are classified as unstable.

## V. Use Case: Detecting Instability

To assess the DSA tools efficiency and usefulness, a set of trial runs was performed using recordings of the Slovenian EPS from 25 November 2024 to 02 December 2024. The recordings were captured at one hour intervals, and for each hour the system state 15 minutes after the full hour was analyzed, since major market driven generation changes are usually settled by then. The calculations were carried out on a workstation computer equipped with an AMD Ryzen Threadripper 7970X 32-core processor, and NVIDIA RTX A1000 8GB GPU, and 4 x 96GB DDR5-5600 RAM. The simulation algorithm supported parallel execution, allowing for up to 64 simultaneous contingency simulations. The average computation time per operating point was 632 s, with a minimum of 237 s and a maximum of 929 s. Model import, initialization, and simulation data export times were fixed at 10 s, 40 s and 16 s, respectively. The remaining computation time was attributed to dynamic simulations. Differences in total calculation time can be explained by variations in the number of active model elements, reflecting the complexity of the system solved by the simulation algorithms, as well as by the number of contingencies requiring evaluation.

Fig. 3 shows the proportion of power setpoints that required adjustment due to the EMS state estimator converging to values outside the generator rated operating limits. Only adjustments for generators located outside Slovenia are included, since only these units are subject to subsequent power corrections. The per unit adjustment is calculated with respect to the rated apparent power of the generator being adjusted. Approximately 75.5% of all setpoints required no adjustment, while most of the remaining adjustments were within the range of -0.5 to 0.5 p.u. Larger adjustments can primarily be attributed to erroneous measurements near the boundaries of the observability area model, where several small generating units are located. Owing to their peripheral location within the model, these units are assigned a lower priority during the state estimation process. Consequently, bad measurements can have a disproportionately large influence on the estimated power setpoints, occasionally resulting in unrealistically high or low values.

Certain network elements, system identifiers, and operating data presented in the following paragraphs have been anonymized for confidentiality and security reasons.

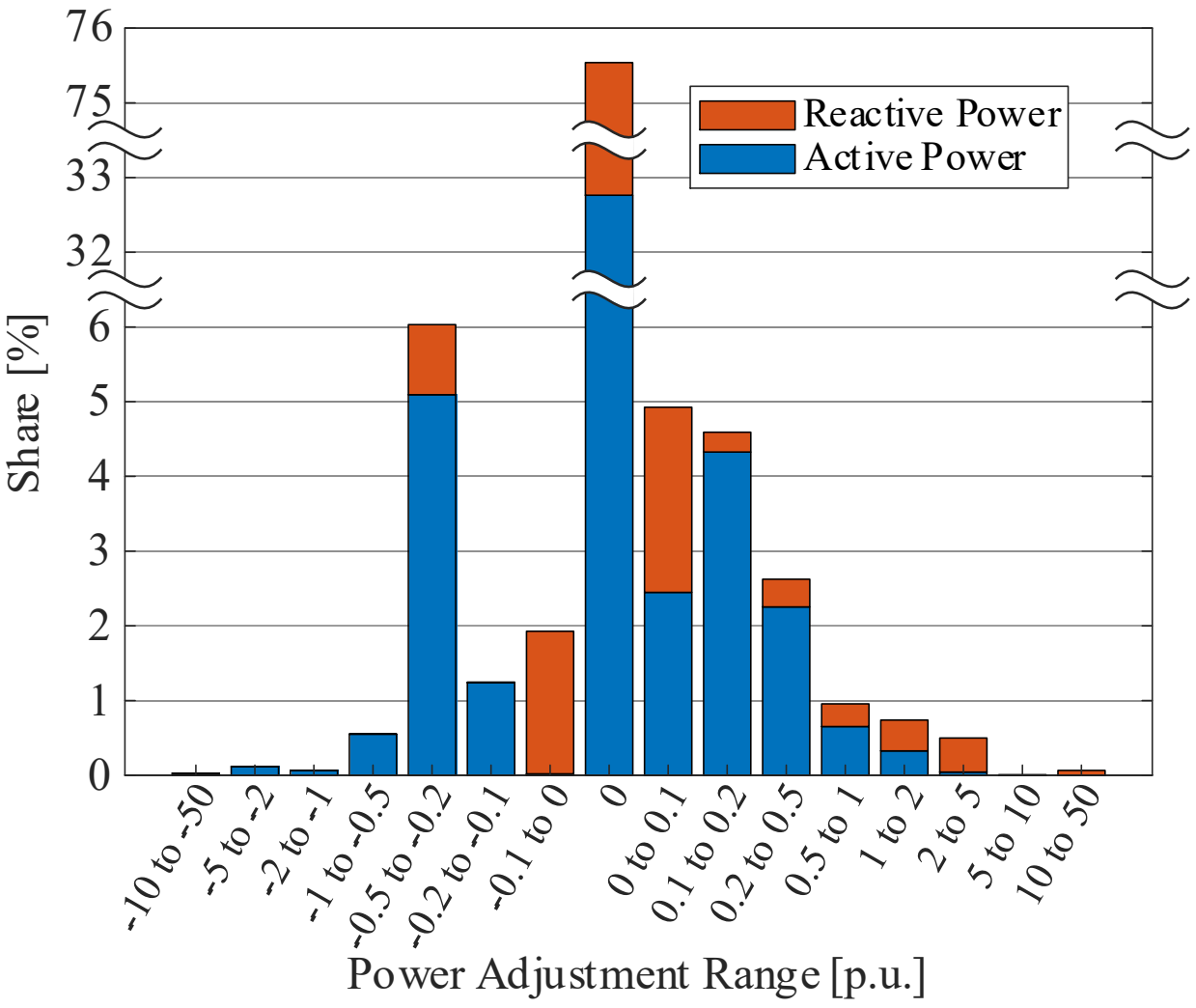

**Fig. 3**: Share of required power adjustments.

Particular attention was given to the transient stability of generator *GEN54* and to the variation of the corresponding CCTs for the three-phase fault on *line44*, represented by the blue curve in Fig. 5. Two near-critical operating conditions were identified, occurring on 29 November at 23:15 and 30 November at 06:15, during which the CCT decreased to approximately 0.15 s. This value corresponds to the upper limit of the required operating time for the first zone of the distance protection, indicating that even a slight increase in fault clearing time could lead to transient instability. To better understand the origin of these low CCT values, the active and reactive power outputs of *GEN54* were analyzed together with the calculated CCTs. As shown in Fig. 5, a clear correlation exists between the generator's operating point—represented by the active power output (green) and reactive power output (orange)—and the resulting CCT values (blue). The results indicate that the transient stability margin of *GEN54* is strongly influenced by its operating conditions, particularly its reactive power exchange with the network.

Under the operating conditions observed on 29 November at 23:15, *GEN54* was operating at its scheduled maximum active power output while simultaneously absorbing a considerable amount of reactive power to support the local voltage profile, which was affected by an excess of reactive power in the surrounding network. The influence of different reactive power consumption setpoints of *GEN54* on the CCT of the fault on *line44* for this operating point is illustrated in Fig. 4. As the generator's reactive power absorption is gradually reduced, a clear improvement in the CCT can be observed, demonstrating that reactive power dispatch can serve as an effective remedial measure for increasing the transient stability margin. A reactive power setpoint of -0.21 p.u. represents a suitable compromise, as it still provides a degree of local voltage support while significantly reducing the likelihood of transient instability following the considered contingency. Nevertheless, reducing the reactive power absorption of *GEN54* may require the system operator to compensate by engaging other reactive power support resources, such as nearby generators, or shunt compensation devices, to maintain acceptable voltage levels throughout the network.

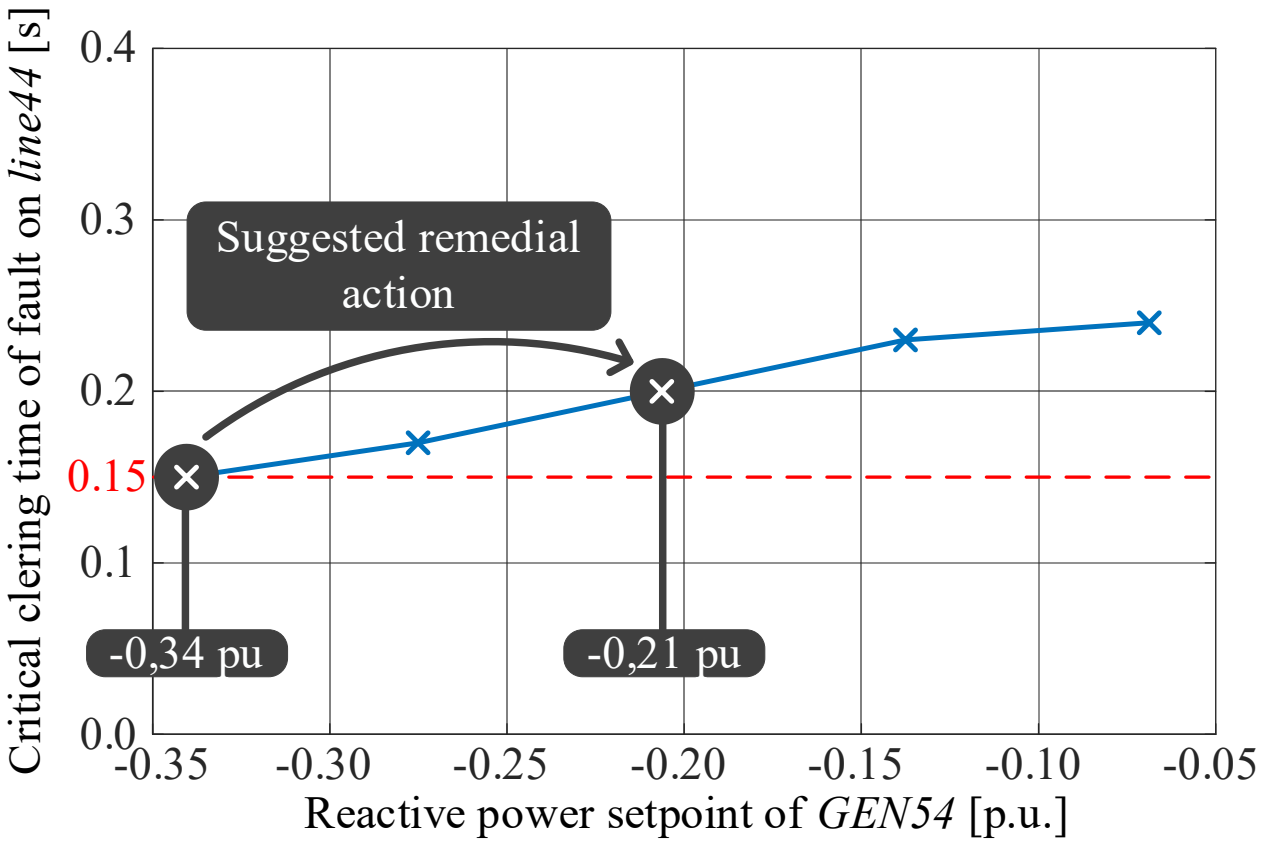

**Fig. 4**: The critical clearing times for the fault on *line44* for different setpoints of reactive power of generator *GEN54*.

For online dynamic security assessment, it is essential that stability information is presented to control room operators in an intuitive and easily interpretable manner, allowing critical operating conditions to be identified without extensive analysis. Fig. 6 illustrates a possible visualization for the operating conditions on 29 November at 23:15. The abscissa lists the generators that lose synchronism when contingency clearing times exceed their respective CCTs, while the ordinate represents the CCT scale, providing operators with a direct indication of the severity of each contingency. Each point in the figure corresponds to one of the contingencies evaluated by the DSA tool. Green, yellow, and red markers denote the most critical contingency for each affected generator, whereas blue markers represent additional contingencies that also lead to instability of the corresponding generator. By selecting or hovering over an individual data point, the operator is presented with detailed information describing the associated contingency and the affected equipment. In the example shown in Fig. 6, the detailed view corresponds to the previously discussed fault on *line44*, highlighting *GEN54* as the critical generator, indicating that remedial actions related to its operating point or to equipment in its electrical vicinity could substantially improve the transient stability of the system.

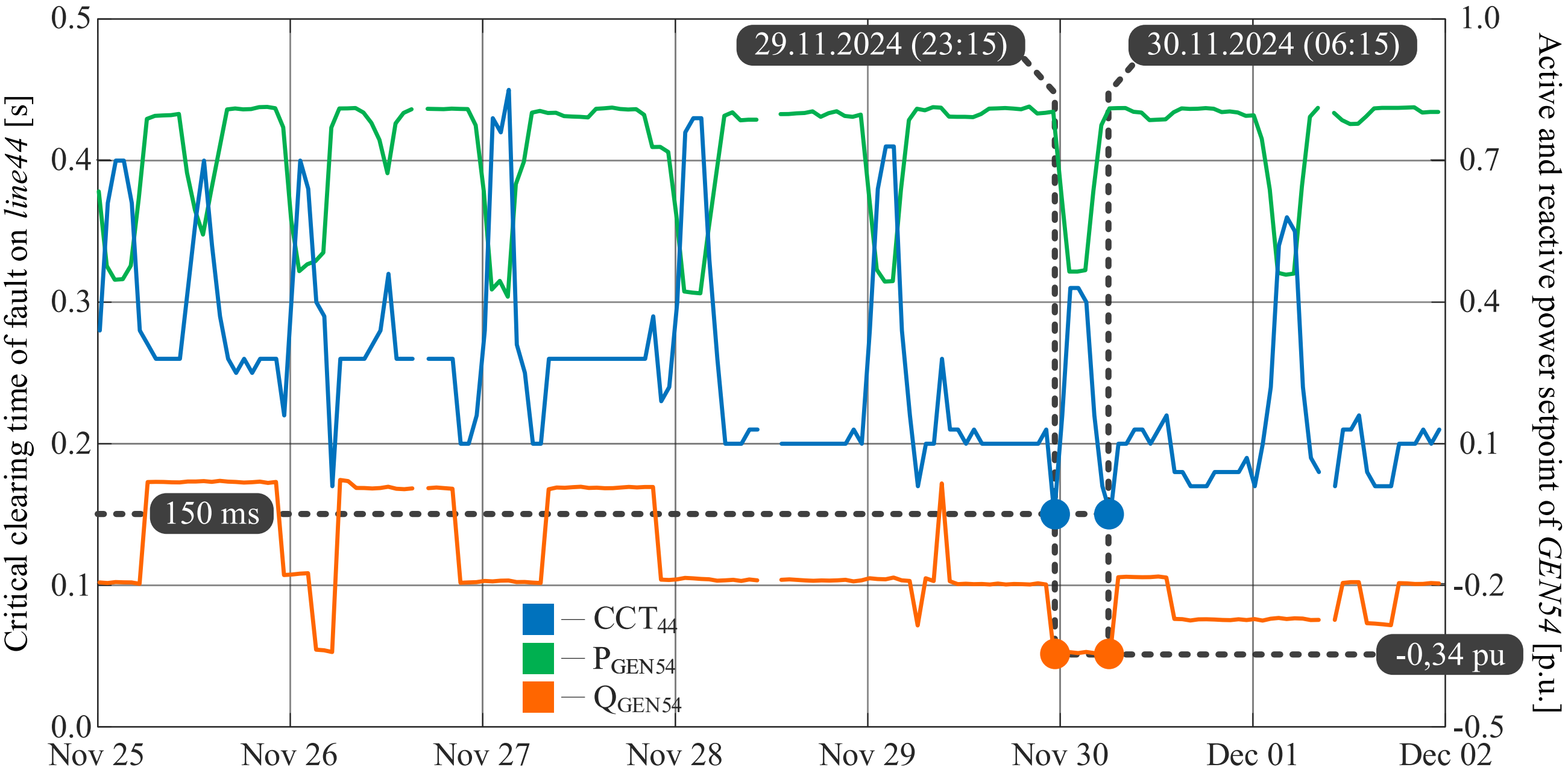

**Fig. 5**: Evolution of the critical clearing time for the fault on *line44* and the corresponding active and reactive power output of generator *GEN5.*

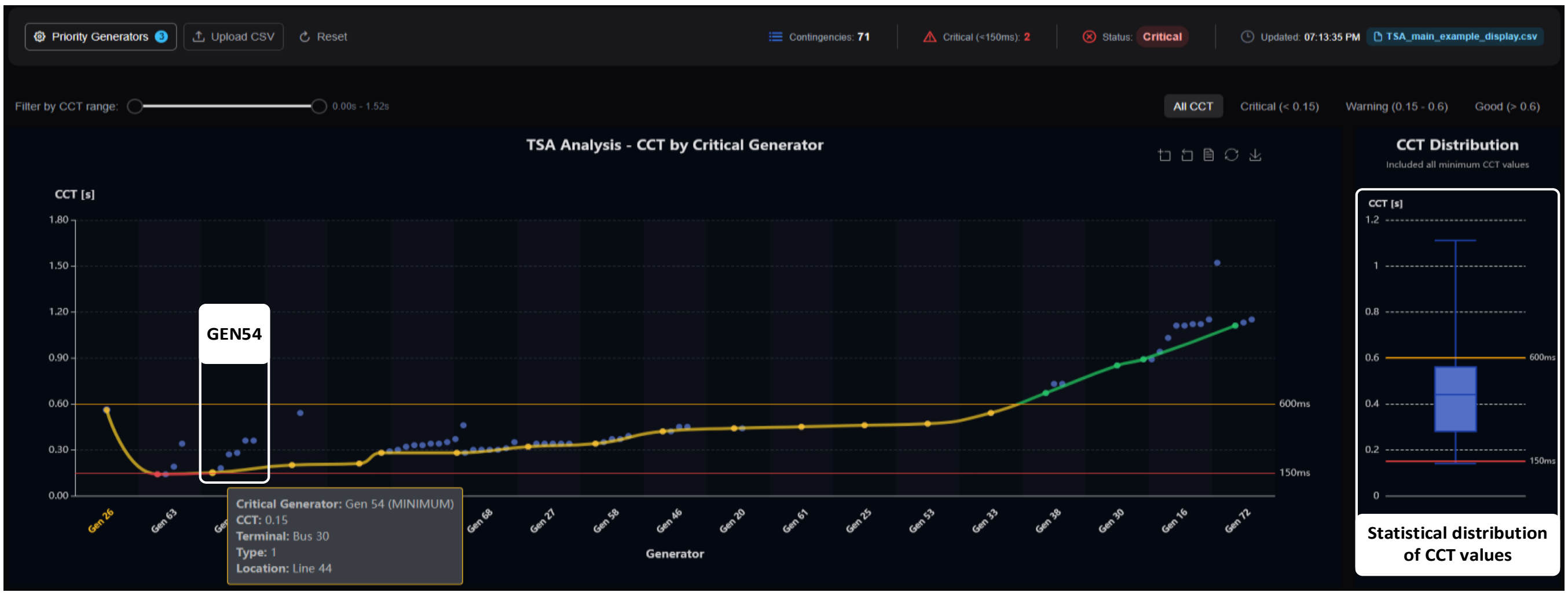

**Fig. 6**: Graphical representation of power system transient stability for 29 November at 23:15.

## VI. Conclusions

This paper presents a tool for dynamic security assessment of the Slovenian power system and demonstrates its use on a real-world case study. The proposed DSA framework combines a detailed dynamic model of the Slovenian EPS with steady-state representations of neighboring systems, initialized using data obtained from the EMS. The procedure includes systematic model preparation and validation against field measurements, followed by contingency-based simulations for the assessment of transient, frequency, and small signal stability. Relevant stability indices, including critical clearing times, minimum and maximum frequency, maximum absolute rate of change of frequency, frequency margin, and relative damping are derived to support operational decision making. The tool was applied to evaluate system security for the period between 25 November and 02 December 2024, where the analysis enabled the identification of critical operating conditions and the development of potential remedial actions to improve dynamic security. Although the current execution time does not yet allow fully real-time operation, the modular design of the tool provides a strong foundation for further optimization.

Possible improvements to speed up the calculation time include deployment on industrial-grade server hardware with up to 256 CPU cores, enabling all contingencies to be simulated simultaneously, the development of a contingency screening algorithm to identify contingencies that are likely to cause instability and simulate only those, and the inclusion of a selective method for eigenvalue calculation to improve the small signal stability assessment time.

Another planned improvement is to enhance the interconnections between the model and the Continental Europe synchronous area. At present, these interconnections are represented only by fixed equivalent steam powered generator models. Future work includes integrating online monitoring of the European electricity generation mix and applying appropriate adaptations to the models and their, as well as the detailed modelling of loads to enable the assessment of types of stabilities that are currently not considered, such as voltage stability and converter-driven stability.